\pdfoutput=1

\documentclass[acmtog,nonacm]{acmart}

\AtBeginDocument{%
  }

\usepackage{amsmath}
\usepackage{enumitem}

\usepackage{booktabs}
\usepackage{colortbl}

\begin{document}

\title{MyoFLAME: Inverse-Physics Muscle Activation for Statistical 3D Face Models}

\author{Yixuan Shen}
\orcid{0009-0002-7653-0158}
\affiliation{%
  \institution{Drexel University}
  \country{USA}
}

\author{Yuyang Ji}
\orcid{0009-0005-8483-9659}
\affiliation{%
  \institution{Drexel University}
  \country{USA}
}

\author{Ren Wang}
\orcid{0000-0002-6366-8898}
\affiliation{%
  \institution{Illinois Institute of Technology}
  \country{USA}
}

\author{Kaidi Xu}
\orcid{0000-0003-4437-0671}
\affiliation{%
  \institution{City University of Hong Kong}
  \country{China}
}

\author{Feng Liu}
\orcid{0000-0003-2103-4659}
\email{fl397@drexel.edu}
\authornote{Corresponding author.}
\affiliation{%
  \institution{Drexel University}
  \country{USA}
}

\renewcommand{\shortauthors}{Shen et al.}

\begin{abstract}
Parametric 3D face models such as FLAME have become a common interface for monocular face regression, performance capture, facial animation, and avatar systems. While compact and widely adopted, these models describe how the facial surface deforms but not which anatomical structures explain that deformation: a captured smile carries no information about whether it is best explained by Zygomaticus Major or Risorius, or whether its activation pattern is bilaterally symmetric in muscle space. We introduce \textbf{MyoFLAME}, a drop-in biomechanical companion to FLAME that adds an anatomical interpretation layer to any FLAME-fitted face while preserving the FLAME interface end-to-end. Given any FLAME $(\beta, \psi, \mathrm{pose})$ input, MyoFLAME produces a coordinated three-layer anatomical output: 42 named muscle activation coordinates, the supporting skull mesh, and the matching skin surface, aligned with FLAME's own output. These coordinates are defined by
a constrained inverse-physics projection of FLAME-derived surface
displacement onto a jaw-conditioned hybrid muscle-response basis
rather than by in vivo measurements of physiological muscle effort. Our approach combines a hybrid physical
response basis (linear-elastic finite-element responses for bone-to-skin
muscles with analytic ring-contraction responses for sphincters, constructed
once from a canonical template and precomputed across a calibrated jaw
grid) with closed-form linear maps from FLAME
identity coefficients to per-subject skull and muscle-attachment geometry, eliminating the need for a learned identity-to-anatomy module. Per-sample inverse-physics optimization is then amortized into a compact residual surrogate, delivering activation-coordinate inference at interactive rates.
Project page: \url{https://vilab-group.com/project/myoflame/}
\end{abstract}




\begin{teaserfigure}
  \includegraphics[width=\textwidth]{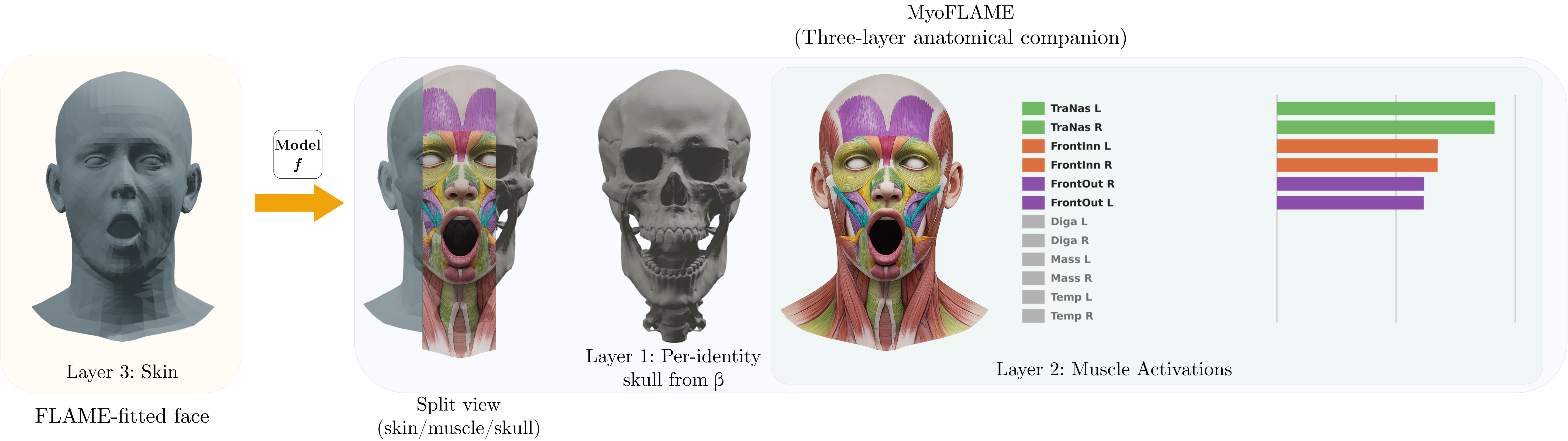}
\caption{\textbf{MyoFLAME: a drop-in anatomical companion to statistical 3D face models.} Given any FLAME-fitted face as input (left), MyoFLAME returns a coordinated three-layer anatomical output, ordered from deepest to most superficial: a per-identity skull derived from FLAME identity coefficients through a closed-form $\beta$-linear map (Layer 1, deep); a muscle layer carrying 42 named muscle activation coordinates, of which 36 are expression-active and the 6 jaw channels are masked in the skin forward, jaw rotation being carried by FLAME's LBS (Layer 2, middle, with the top-ranked coordinates shown by magnitude); and a skin surface aligned with FLAME's own output (Layer 3, superficial). The companion preserves the FLAME interface end-to-end: existing FLAME-based workflows operate unchanged while gaining an anatomical interpretation layer over any captured expression. }
  \label{fig:teaser}
  \vspace{2mm}
\end{teaserfigure}

\maketitle

\noindent
{\small\textit{This is the arXiv version of our paper published
at SIGGRAPH Asia 2026. The published version is available at
\href{https://doi.org/10.1145/3829340.3842189}
{https://doi.org/10.1145/3829340.3842189}.
Copyright 2026 held by the authors.
Licensed under CC BY 4.0.}}
\par\medskip

\section{INTRODUCTION}\label{sec:intro}

Three-dimensional (3D) face and head models such as the Basel Face
Model~\cite{paysan2009bfm}, FLAME~\cite{li2017flame},
FaceScape~\cite{yang2020facescape}, and the recent GNM
Head~\cite{ploumpis2026gnmhead} have become foundational
representations for modern facial computing, from entertainment and
telepresence to clinical and biomechanical research. These models
encode facial geometry in compact statistical parameter spaces, and
the FLAME parameter vector $(\beta, \psi, \mathrm{pose})$ serves as
a common interface across monocular face
regressors~\cite{feng2021deca, danecek2022emoca, filntisis2023spectre},
performance-capture systems~\cite{bolkart2023instant},
facial-animation pipelines~\cite{cudeiro2019voca}, and avatar
systems~\cite{zielonka2023insta}. This representation is widely
adopted but anatomically opaque: the FLAME expression vector $\psi$
describes how the facial surface moves, not which muscles explain
that motion. Standard FLAME outputs therefore cannot answer
muscle-level questions such as whether a smile is best explained by
Zygomaticus Major or Risorius, or whether a recovered expression is
bilaterally asymmetric in muscle space.

A successful template for adding anatomical layers to a parametric
body without breaking its interface has emerged in the
body-modeling literature. SKEL~\cite{keller2023skel} re-rigged
SMPL~\cite{loper2015smpl} with an anatomically accurate skeleton;
OSSO~\cite{keller2022osso} and HIT~\cite{keller2024hit} extended
this line by recovering bones and internal tissue volumes from the
body surface. None of these models replaces SMPL: each consumes
SMPL output and returns an additional anatomical interpretation
alongside it, so downstream tools that already operate in SMPL
space continue to work. We pursue the facial analog, but the
translation is non-trivial. For articulated bodies, much of the
pose variation follows a rigid skeletal hierarchy, so skeletal
anatomy is a natural companion to the surface representation;
facial expression, by contrast, arises from distributed soft-tissue
actuation by dozens of muscles around a rigid cranium and an
articulated mandible. A facial anatomical companion therefore calls
for muscle activation coordinates, not joint angles alone, in a
representation that lives alongside FLAME rather than beneath it.

Adjacent work addresses pieces of this goal but not the
combination. FLAME-based anatomical analyses have fitted skull and
muscle-network geometry to FLAME heads and measured muscle length
and strain under FLAME-driven expressions~\cite{tran2023facialmuscle},
treating the FLAME deformation as the driver rather than exposing a
muscle-actuated forward model or an inverse muscle coordinate.
Subject-specific simulators~\cite{ichim2017phace, kadlecek2019building}
achieve high fidelity but require per-subject calibration and
expose simulator-internal degrees of freedom. Generalized forward
models~\cite{yang2024generalized} fit unseen identities but their
latent coordinates remain simulator-internal and unaligned with
FLAME. Monocular
regressors~\cite{feng2021deca, danecek2022emoca, filntisis2023spectre}
recover FLAME coefficients from images but leave the muscle layer
unobserved. Taken together, prior work provides FLAME-aligned
anatomical analysis on one side and biomechanical muscle actuation
on the other, but not a drop-in FLAME companion that maps
FLAME states into named inverse-physics muscle coordinates while
retaining a muscle-response forward model.

We present \textbf{MyoFLAME}, a drop-in biomechanical companion to
FLAME that adds an anatomical interpretation layer to FLAME
expressions while preserving the FLAME interface end-to-end. Given
any FLAME $(\beta, \psi, \mathrm{pose})$ input, MyoFLAME produces a
coordinated three-layer anatomical output: named muscle activation
coordinates, the supporting skull mesh, and the matching skin
surface, aligned with FLAME's own surface output. Throughout this paper, activation denotes an inverse-physics
coordinate defined by a constrained projection of FLAME-derived
surface displacement onto a jaw-conditioned hybrid muscle response
basis (Sec.~\ref{sec:inverse}), rather than an in vivo measurement
of physiological muscle effort. Existing FLAME-based
workflows continue to operate unchanged, while gaining the ability
to ask which modeled muscle responses best account for a recovered
expression and how the underlying skeleton and per-muscle
attachments adapt to identity. MyoFLAME is a lightweight anatomical
translation layer over FLAME, not a competing face model. The
inverse solve itself is standard; the contribution is the companion
formulation: a named muscle activation coordinate system, an
explicit physics-derived forward model on FLAME topology, and
identity-dependent skull and muscle-attachment geometry, all
attached to existing FLAME fits without per-subject biomechanical
calibration.

We realize this companion design through three technical
ingredients: a hybrid physical response basis combining
linear-elastic finite-element responses for bone-to-skin muscles
with analytic ring-contraction responses for sphincters,
precomputed once on a canonical template; closed-form linear maps
from FLAME identity coefficients $\beta$ to per-subject skull and
muscle-attachment geometry; and a fast inverse path that amortizes
per-sample inverse-physics optimization into a compact residual
surrogate for millisecond-scale inference. Beyond these
ingredients, we diagnose and correct a Dirichlet-boundary
teeth-wall artifact in the canonical FLAME tetrahedralization that
prevents physical lip retraction, with a reproducible correction
reusable by future FLAME-based FEM pipelines.

In summary, the contributions of this work are:
\begin{itemize}[leftmargin=*, itemsep=0pt, topsep=2pt]
\item \textbf{MyoFLAME, a drop-in biomechanical companion to
      FLAME}: a FLAME-compatible model that adds a named
      inverse-physics muscle-coordinate interpretation to any
      FLAME-fitted face without modifying FLAME or its downstream
      consumers.
\item \textbf{A hybrid physical response basis for facial
      muscles}: linear-elastic FEM columns for bone-to-skin
      muscles combined with analytic ring-contraction columns for
      sphincters, constructed once from the canonical template, conditioned on jaw state, and shared across identities.
\item \textbf{Closed-form identity-to-anatomy maps}: per-subject
      skull and per-muscle attachment geometry, exactly linear
      in $\beta$ by construction, removing the need for a learned
      identity module.
\item \textbf{A fast inverse-physics surrogate}: a compact
      residual model that amortizes per-sample optimization into
      millisecond-scale activation-coordinate inference, fusing a
      closed-form analytic prior with a small learned correction.
\end{itemize}
\section{RELATED WORK}\label{sec:related}

\subsection{Statistical Parametric Face Models}
Three-dimensional face modeling is dominated by linear shape spaces
learned from 3D scan collections, a paradigm introduced by Blanz
and Vetter~\cite{blanz1999morphable} and surveyed by Egger
\emph{et al.}~\cite{egger2020threemm}. The Basel Face
Model~\cite{paysan2009bfm} is the first widely adopted public 3DMM;
FLAME~\cite{li2017flame} adds linear blend skinning at the neck,
jaw, and eye joints and has become the most widely used open-source
face model; SMPL-X~\cite{pavlakos2019smplx} extends SMPL with
FLAME-style face articulation; FaceScape~\cite{yang2020facescape}
and FaceVerse~\cite{wang2022faceverse} push detail and texture
realism with larger captured corpora; and the recent GNM
Head~\cite{ploumpis2026gnmhead} extends the family to a unified
head model with ocular and intra-oral geometry. 
Beyond conventional linear shape spaces, nonlinear morphable 
models improve facial representation capacity~\cite{hou2023infamous} and geometric 
detail through learned shape decoders \cite{tran2019towards}. 
Learning-based approaches further enable dense 3D shape
correspondence \cite{liu2020learning,liu2023learning},
as well as face modeling and registration from heterogeneous
raw 3D scans \cite{liu20193d,bahri2021shape}. In parallel, monocular 3D face 
reconstruction methods have advanced through joint facial 
alignment and shape regression \cite{liu2016joint,liu2018joint}, as well 
as disentangled identity and non-identity shape representations 
\cite{liu2018disentangling}.
Monocular
regressors~\cite{feng2021deca, danecek2022emoca, filntisis2023spectre, retsinas2024smirk}
recover these statistical parameters from in-the-wild images.
Across this family, the expression coordinates describe facial
deformation without directly encoding the muscle responses that
account for it. MyoFLAME does not displace this family; it
operates on FLAME parameters and returns a complementary
muscle-coordinate and anatomical interpretation.

\subsection{Physical and Simulation-based Face Models}
Soft-tissue facial simulation splits into subject-specific
simulators and generalized forward models. Subject-specific
systems build a calibrated biomechanical face for one identity:
inferring muscle activations from sparse motion
capture~\cite{sifakis2005face}, automating subject-specific
anatomical simulators~\cite{cong2015anatomical, bao2019high},
constraining FACS-style rigs with physics
residuals~\cite{kozlov2017enriching}, embedding anatomy-informed
blendshape constraints~\cite{ichim2017phace}, learning
heterogeneous tissue stiffness and prestrain from
data~\cite{kadlecek2019building}, and providing the anchor-frame
pipeline behind today's 4D facial
datasets~\cite{beeler2011anchor}. Recent work shifts toward
generalized forward surrogates that fit unseen identities without
per-subject re-calibration: learning quasistatic models from
data~\cite{srinivasan2021learning}, implicit physical face
models~\cite{yang2023implicit}, physics residuals attached to
DECA-style regressors~\cite{wagner2023softdeca}, neural forward
surrogates~\cite{yang2024generalized, corigliano2025neuriphy},
and interactive shell-and-contact
simulation~\cite{fernandez2025interactive}. Many of these embed a
learned skin residual to absorb model error. MyoFLAME instead
keeps a hybrid physics-derived forward model with no learned skin
correction and exposes named muscle activation coordinates derived
from FLAME states. Identity-dependent skull and muscle-attachment
geometry is supplied by closed-form $\beta$-linear maps, while the
canonical muscle-response basis is shared across identities.

\subsection{Biomechanical Body Models and Anatomy Fitting}
Re-parameterizing surface body models with internal anatomy is an
active area: SKEL~\cite{keller2023skel} re-rigs
SMPL~\cite{loper2015smpl} with an anatomically accurate skeleton,
OSSO~\cite{keller2022osso} and HIT~\cite{keller2024hit} recover
bone and tissue from the body surface,
AddBiomechanics~\cite{werling2023addbiomechanics} provides
large-scale biomechanical labeling for motion capture, and
Xia~\emph{et al.}~\cite{xia2025reconstructing} infer skeletons
from single images. 
Beyond anatomical reconstruction, explicit biomechanical 
representations have also been used to support interpretable 
human motion analysis, including exercise coaching 
\cite{ji20263d} and clinical gait assessment 
\cite{chen2026biogait}.
The face counterpart is more fragmented.
Ploumpis \emph{et al.}~\cite{ploumpis2020complete} unify face,
cranium, ears, and inner mouth in a universal head 3DMM, and GNM
Head~\cite{ploumpis2026gnmhead} adds internal ocular and
intra-oral anatomy; neither includes a muscle-actuation layer.
AutoSkull~\cite{milojevic2024autoskull},
Skull-to-Face~\cite{liang2025skulltoface}, and
SCULPTOR~\cite{qiu2022sculptor} address skull inference and
parametric skull generation; BFSM~\cite{wang2025bfsm} extends
this line to a bidirectional face--skull morphable model with a
tissue-thickness component. Closest to our setting, Tran
\emph{et al.}~\cite{tran2023facialmuscle} fit skull and muscle
action-line networks to FLAME heads and measure muscle length and
strain under FLAME-driven expressions, but define no actuation
layer and no inverse muscle coordinate. MyoFLAME complements
these geometry-first approaches with a named inverse-physics
muscle-coordinate layer and a muscle-response forward model on
FLAME topology: a single companion call returns the 42 muscle
activation coordinates together with the deformed skull and
mandible aligned to the FLAME-fitted surface.

\subsection{Muscle Activation Inference and FACS}
Facial Action Coding~\cite{ekman1978facs} is the canonical
interpretable description of observable facial actions, but
Action Units do not form a one-to-one coordinate system over
individual anatomical muscles.
Animatomy~\cite{choi2022animatomy} exposes anatomically inspired
muscle curves to animator workflows but operates outside the
FLAME coordinate system and targets art-directed control rather
than inference. Electromyography-based
methods~\cite{buchner2025eifer} learn bidirectional mappings
between surface EMG and FLAME-style expression spaces but
require sensor instrumentation. Image-based
regressors~\cite{feng2021deca, danecek2022emoca, filntisis2023spectre, retsinas2024smirk}
predict only FLAME coefficients, leaving the muscle layer
unobserved. MyoFLAME closes this gap from the model side: a
companion that maps an existing FLAME fit to named inverse-physics
muscle coordinates defined by a fixed response basis. These
coordinates provide a substrate for future EMG calibration,
comparison with canonical AU--muscle associations, and
muscle-space asymmetry analysis.
\begin{figure*}[t]
  \centering
  \includegraphics[width=\textwidth]{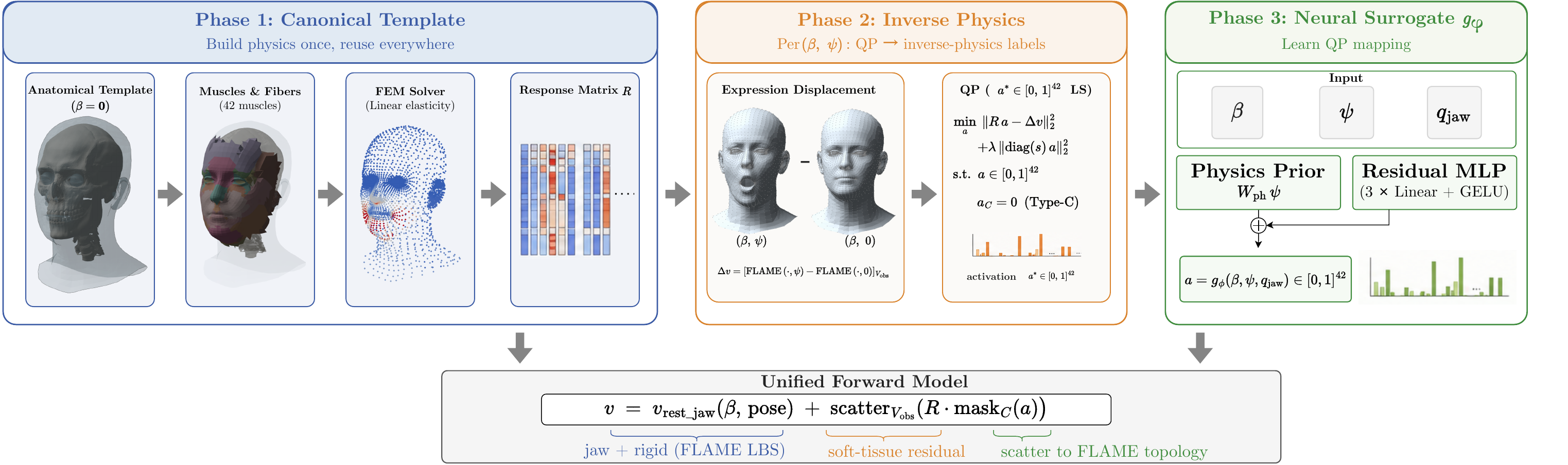}
\caption{MyoFLAME pipeline overview. \emph{Offline (Phases 1--2):}
on the FLAME~\cite{li2017flame} mean identity we build a canonical
skull, volumetric tet mesh, per-muscle vertex groups and fiber
field, and precompute the $5\!\times\!5$ jaw-conditioned hybrid
response grid $R(q_\mathrm{jaw}) \in \mathbb{R}^{11343 \times 42}$. For each
(LYHM~\cite{dai2020lyhm} identity,
D3DFACS~\cite{cosker2011d3dfacs} expression) pair, an inverse
quadratic program estimates the inverse-physics activation
coordinates $a^{\ast}$ by minimizing a bounded, regularized
reconstruction objective for the FLAME-derived skin displacement
$\Delta v$. \emph{Online (Phase 3 + Unified Forward Model):} a
small regressor $g_\phi$ replaces the QP at inference, mapping
FLAME $(\beta, \psi, q_\mathrm{jaw})$ to $a$; the forward model
then synthesizes the skin as
$v_{\psi=0}(\beta, \mathrm{pose})
+ \mathrm{scatter}\bigl(
T_{\mathrm{pose}\leftarrow q}\,R(q_\mathrm{jaw})\,
\mathrm{mask}_\mathrm{C}(a)\bigr)$.
The per-identity skeleton is supplied by closed-form
$\beta$-linear displacement maps (Sec.~\ref{sec:morphology}).}
  \Description{Two-row pipeline diagram. The top row shows the
  offline labeling stage: the canonical FLAME mean identity feeds
  a skull and tetrahedral mesh construction, muscle and fiber
  assignment, and a finite-element solve combined with analytic
  sphincter responses that together produce a 42-column hybrid
  jaw-conditioned response grid R. Each LYHM identity and D3DFACS expression
  then enters a quadratic program that returns the muscle
  activation coordinates. The bottom row shows the online
  inference stage: a neural regressor g phi maps FLAME parameters
  to activation coordinates, and the forward equation combines a
  zero-expression posed skin with the pose-transported, masked response term to
  produce the final skin and skeleton meshes.}
  \label{fig:pipeline}
\end{figure*}

\section{METHOD}\label{sec:method}

\subsection{Overview}\label{sec:overview}

MyoFLAME takes as input a FLAME parameter triplet
$(\beta, \psi, \mathrm{pose})$ and outputs a $42$-channel vector
of muscle activation coordinates $a$, together with FLAME-aligned
skull and skin meshes (Fig.~\ref{fig:pipeline}); $36$ of the $42$
channels are expression-active (Sec.~\ref{sec:params}). An offline
stage builds a canonical anatomical template on the FLAME mean
identity and precomputes a jaw-conditioned hybrid response grid
$R(q_\mathrm{jaw})$, then uses an
inverse-physics quadratic program to estimate activation labels
$a^{\ast}$ for each training sample. An online stage replaces the
QP with a learned regressor $g_\phi$ that produces the coordinates,
after which the meshes follow from
closed-form forward evaluation. Per-subject anatomy is supplied by
closed-form $\beta$-linear displacement maps, with no neural
identity module (Sec.~\ref{sec:morphology}).
The remainder
of this section follows the pipeline: muscle parameter space
(Sec.~\ref{sec:params}), canonical template construction
(Sec.~\ref{sec:fit-template}), the forward model that defines what
the inverse problem inverts (Sec.~\ref{sec:forward-formula}),
per-identity anatomy maps (Sec.~\ref{sec:morphology}),
inverse-physics labeling (Sec.~\ref{sec:inverse}), and the neural
surrogate (Sec.~\ref{sec:gphi}).

\subsection{Parameter Space and Muscle Classes}\label{sec:params}

The forward model uses
\begin{equation}
(\beta, \mathrm{pose}, a), \quad
\beta \in \mathbb{R}^{300}, \quad
\mathrm{pose} \in \mathbb{R}^{15}, \quad
a \in [0,1]^{42},
\label{eq:params}
\end{equation}
where $\mathrm{pose} = [\theta_\mathrm{global}; \theta_\mathrm{neck};
\theta_\mathrm{jaw}; \theta_\mathrm{eye\_L}; \theta_\mathrm{eye\_R}]$
is FLAME's five-joint axis-angle vector. We write
$q_\mathrm{jaw}=(q_\mathrm{open},q_\mathrm{lateral},q_\mathrm{protrusion})
\in \mathbb{R}^{3}$ for physical jaw coordinates, with
$q_\mathrm{protrusion}=0$ retained only as an interface slot in the present
model; standard FLAME supplies no translational jaw degree of freedom. A calibrated bicubic
jaw manifold maps $q_\mathrm{jaw}$ to $\theta_\mathrm{jaw}$, and a
bounded deterministic inverse maps fitted FLAME jaw poses back to
$q_\mathrm{jaw}$. The $42$ channels comprise the named-muscle vocabulary listed in
Tab.~\ref{tab:muscles} and split into three physics classes:
\begin{itemize}[leftmargin=*, itemsep=0pt, topsep=2pt]
  \item \textbf{Type A} ($32$ muscles): linear-fiber bone-to-skin
        muscles generating per-tet active stress along the fiber
        direction $\boldsymbol{m}_0(e)$.
  \item \textbf{Type B} ($4$ muscles): sphincters modeled as radial
        ring-contraction around a template-defined ring center.
  \item \textbf{Type C} ($6$ muscles): jaw musculature whose
        dominant mechanical effect is jaw rotation. Because FLAME's
        LBS already encodes the jaw joint, applying $R(q_\mathrm{jaw})\,a$ on
        Type-C indices would double-count this motion; the forward
        model masks these indices at inference
        (Sec.~\ref{sec:forward-formula}).
\end{itemize}
We write $\mathcal{C}$ for the six Type-C indices (Masseter,
Temporalis, and Digastric, each left/right) and
$\mathcal{I} = \{1, \dots, 42\} \setminus \mathcal{C}$, with
$|\mathcal{I}| = 36$, for the expression-active channels. The $42$-channel vector thus defines the companion's output
interface: the channels in $\mathcal{I}$ are the free coordinates
of the inverse and forward models, while the Type-C channels are
structurally zero, retained so that the channel enumeration
matches the vocabulary of Tab.~\ref{tab:muscles}.

\begin{table}[t]
\caption{The $42$-channel named-muscle vocabulary. Each row is one
muscle group; Ch.\ counts its channels. Type-A and Type-B channels
form the $36$ expression-active coordinates; Type-C channels are
structurally zero in the skin forward (Sec.~\ref{sec:forward-formula}).}
\label{tab:muscles}
\small
\resizebox{1\linewidth}{!}{
\begin{tabular}{@{}llccl@{}}
\toprule
Muscle & Abbrev. & Pair & Ch. & Type / status \\
\midrule
Frontalis (inner)                       & FrontInn & L/R & 2 & A / active \\
Frontalis (outer)                       & FrontOut & L/R & 2 & A / active \\
Corrugator Supercilii                   & CorSup   & L/R & 2 & A / active \\
Depressor Supercilii                    & DepSup   & L/R & 2 & A / active \\
Procerus                                & Proc     & L/R & 2 & A / active \\
Nasalis (transverse)                    & TraNas   & L/R & 2 & A / active \\
Levator Labii Sup.\ Alaeque Nasi        & LLSAN    & L/R & 2 & A / active \\
Levator Labii Superioris                & LLS      & L/R & 2 & A / active \\
Zygomaticus Major                       & ZygMaj   & L/R & 2 & A / active \\
Zygomaticus Minor                       & ZygMin   & L/R & 2 & A / active \\
Levator Anguli Oris                     & LAO      & L/R & 2 & A / active \\
Risorius                                & Riso     & L/R & 2 & A / active \\
Buccinator                              & Bucc     & L/R & 2 & A / active \\
Depressor Anguli Oris                   & DAO      & L/R & 2 & A / active \\
Depressor Labii Inferioris              & DLI      & L/R & 2 & A / active \\
Mentalis                                & Ment     & L/R & 2 & A / active \\
\midrule
Orbicularis Oculi                       & OOcul    & L/R & 2 & B / active \\
Orbicularis Oris                        & OOris    & U/L & 2 & B / active \\
\midrule
Masseter                                & Mass     & L/R & 2 & C / masked \\
Temporalis                              & Temp     & L/R & 2 & C / masked \\
Digastric                               & Diga     & L/R & 2 & C / masked \\
\midrule
\multicolumn{3}{@{}l}{Total}            &          42   & - \\
\bottomrule
\end{tabular}}
\end{table}

\subsection{Canonical Template}\label{sec:fit-template}

The canonical template, built once on the FLAME mean identity,
supplies four artifacts that all downstream identities reuse: a
skull mesh, a volumetric tetrahedral mesh, per-muscle vertex
groups with a fiber field, and the hybrid response grid
$R(q_\mathrm{jaw})$.

\paragraph{Skull and tetrahedralization.} The cranium and mandible
meshes are derived from the \emph{Human Male Skull} model by Ruslan
Gadzhiev~\cite{gadzhiev2017skull}, licensed under CC~BY~4.0. We post-process them in Blender,
including mesh edits that enforce bilateral symmetry. Together with the
cervical spine mesh, they are aligned to the FLAME mean skin by a thin-plate-spline warp
at hand-curated landmarks. Volumetric tetrahedralization yields
the FEM mesh; skull-proximal tetrahedra provide Dirichlet
boundaries. We additionally remove $193$ fully pinned tetrahedra
inside the mouth cavity that would otherwise rigidify
lip-retraction expressions, freeing $95$ mouth vertices while
retaining three isolated pins; the correction is defined by a
geometric mouth-box filter.

\paragraph{Fiber field.} Fiber directions $\boldsymbol{m}_0(e)$
inside each muscle belly are obtained by solving a Laplacian with
Dirichlet boundaries at the origin and insertion vertex groups;
the negative gradient of the resulting scalar field defines
$\boldsymbol{m}_0(e)$ per tet. The Z-Anatomy human male model~\cite{zanatomy2024}
is used only as a reference for validating muscle-fiber directions.

\paragraph{Hybrid response basis $R$.} The $42$ columns of $R(q_\mathrm{jaw})$
come from two physical models. For each FEM-based muscle column
$i \in \mathrm{TypeA} \cup \mathrm{TypeC}$, the active stress in
tet $e$ is
\begin{equation}
\boldsymbol{\sigma}_e(a_i)
= C(\mathrm{depth}_e)\,\boldsymbol{\varepsilon}_e
- \sigma_{\max}\,a_i\,\bigl(\boldsymbol{m}_0(e) \otimes \boldsymbol{m}_0(e)\bigr),
\label{eq:active-stress}
\end{equation}
with depth-dependent isotropic elasticity
$C(\mathrm{depth}_e)$~\cite{agache1980dermis, samani2007fat, blemker2005fiber}
and Poisson's ratio $\nu=0.495$. Young's moduli are $15$, $2$, and
$8$\,kPa for tetrahedra respectively below $1$\,mm, between $1$ and
$4$\,mm, and at least $4$\,mm from the nearest skin vertex, and
$\sigma_{\max}=150$\,kPa. Setting $a_i = 1$ defines the
unit-activation active-stress contribution of muscle $i$ in
Eq.~\eqref{eq:active-stress}. Assembling this contribution over
the FEM mesh yields the equivalent nodal force vector $F_i$, and
solving the static equilibrium $K\,u_i = F_i$ yields the
volumetric displacement field $u_i$; restricting $u_i$ to the
surface observation set $V_\mathrm{obs}$ and vectorizing gives
column $i$ of $R$:
\begin{equation}
R(0)[:,\,i] = \mathrm{vec}\!\bigl(u_i[V_\mathrm{obs}]\bigr)
\in \mathbb{R}^{11343}.
\label{eq:Rdef}
\end{equation}
The four Type-B sphincter columns are instead computed analytically
as radial unit displacement around a template-defined ring center,
modulated by a per-muscle Gaussian band and a force-length
function. The FEM-based Type-A and Type-C columns and the analytic
Type-B columns together form the hybrid response basis. We solve
the FEM system once on the orientation-valid canonical mesh and
transport its response vectors with the FLAME LBS Jacobian to a
$5\!\times\!5$ grid with jaw opening
$[0,5,10,15,20]^\circ$ and lateral motion
$[-12,-6,0,6,12]^\circ$; Type-B fields are evaluated directly on
each posed FLAME surface. Bilinear interpolation gives
$R(q_\mathrm{jaw})$. For production $R$, we impose approximate bilateral
symmetry at construction by applying reflected-position $4$-NN IDW across
opposite lateral-pose cells; this operation is not an exact vertex permutation.
Production QP labels are raw BVLS solutions and are not bilaterally averaged.
The reported checkpoints for seeds $0$, $1$, and $2$, together with all tables
and figures, use the corrected raw-label corpus. Earlier prototypes instead
used either an exact vertex permutation during response construction or
optional bilateral averaging after label estimation; no reported result uses
either superseded procedure.

\subsection{Forward Model}\label{sec:forward-formula}

The forward model maps $(\beta, \mathrm{pose}, a)$ to a skeleton
mesh and a skin mesh.

\paragraph{Skeleton.} The per-identity skull is supplied by the
closed-form $\beta$-linear displacement map of
Sec.~\ref{sec:morphology}, expanded to full skull-vertex
displacements by the same RBF kernel used at template
construction:
\begin{equation}
M_\mathrm{skull}(\beta)
= M_\mathrm{skull}^{\mathrm{mean}}
+ \mathrm{RBF}\!\bigl(W_\mathrm{anc}\,\beta\bigr),
\label{eq:skeleton-forward}
\end{equation}
where $\mathrm{RBF}(\cdot)$ is fixed linear, so the
identity-dependent skull displacement
$\mathrm{RBF}(W_\mathrm{anc}\,\beta)$ remains exactly linear in
$\beta$. The mandible is posed by $q_\mathrm{jaw}$ through a rigid
transform at the temporomandibular joint. The skeleton is
identity-dependent but does not enter the skin objective.

\paragraph{Skin.} The skin is the sum of a zero-expression posed
FLAME surface and a muscle-driven displacement:
\begin{equation}
\resizebox{0.97\columnwidth}{!}{$
v(\beta, \mathrm{pose}, a)
= \underbrace{\mathrm{FLAME\_LBS}(\beta, \mathrm{pose}, \psi{=}0)}_{
  v_{\psi=0}(\beta, \mathrm{pose})}
+ \mathrm{scatter}_{V_\mathrm{obs}}\!\bigl(
T_{\mathrm{pose}\leftarrow q}\,R(q_\mathrm{jaw}) \cdot \mathrm{mask}_\mathrm{C}(a)\bigr)
$},
\label{eq:forward-full}
\end{equation}
where the Type-C inference mask is
\begin{equation}
\mathrm{mask}_\mathrm{C}(a)_i =
\begin{cases}
0, & i \in \mathcal{C},\\
a_i, & i \notin \mathcal{C},
\end{cases}
\label{eq:typec-mask}
\end{equation}
Here $R(q_\mathrm{jaw})$ is the bilinearly interpolated jaw-frame basis and
$T_{\mathrm{pose}\leftarrow q}$ is the FLAME LBS-Jacobian vector transport
from its projected jaw-only pose to the requested full pose. The operator
$\mathrm{scatter}_{V_\mathrm{obs}}$ places the
$11{,}343$-vector onto the $3{,}781$ unique observed vertices; the
original $3{,}843$ correspondence rows are deduplicated before use.

\paragraph{Companion consistency.} When $\psi = \mathbf{0}$, a
neutral-expression fast path sets $a = 0$, so Eq.~\eqref{eq:forward-full} reduces to
$v_{\psi=0}$, FLAME's own zero-expression surface, to float32
precision. MyoFLAME therefore agrees with FLAME exactly on any
pose-only motion that involves no expression muscles
(Sec.~\ref{sec:exp-recon}).

\subsection{Per-Identity Anatomy}\label{sec:morphology}

To align the anatomical layers with each subject's identity, we
adapt the skull and muscle-attachment geometry as a function of
$\beta$. We fit a skull map on LYHM~\cite{dai2020lyhm} identities
and fit muscle origin/insertion maps on IDW-adapted identities
following Kadle\v{c}ek and Kavan~\cite{kadlecek2019building}. We
provide three closed-form $\beta$-linear displacement maps:
\begin{align}
\Delta_\mathrm{anc}(\beta) &= W_\mathrm{anc}\,\beta,
  \label{eq:skull-map}\\
\Delta O_i(\beta) &= W_{O,i}\,\beta, \qquad
  O_i(\beta) = O_i^{0} + \Delta O_i(\beta),
  \label{eq:origin-map}\\
\Delta I_i(\beta) &= W_{I,i}\,\beta, \qquad\;\;
  I_i(\beta) = I_i^{0} + \Delta I_i(\beta),
  \label{eq:insertion-map}
\end{align}
for each channel $i$ with a stored attachment map,
where $O_i^{0}, I_i^{0}$ are the canonical-template attachment
positions and $O_i, I_i$ are the bone-origin and skin-insertion
positions stored for channel $i$; $\Delta_\mathrm{anc}$ expands to full
skull-vertex displacements via Eq.~\eqref{eq:skeleton-forward}.
For the four Type-B response columns these stored attachment maps
do not define the radial field: its ring centers, vertices, and
radius/band parameters remain canonical with respect to $\beta$,
and only their jaw-pose transport changes.
Each constituent operator (FLAME shapedirs, RBF kernel at fixed
anchors, IDW with fixed weights) is linear in $\beta$, so the
identity-dependent displacements are exactly linear in $\beta$ by
construction; no neural network is required for identity
adaptation. These maps supply the per-subject skeleton and
muscle-attachment geometry of the anatomical layers; they do not
modify or reassemble the skin-response grid. The jaw-conditioned
response grid $R(q_\mathrm{jaw})$ is constructed once from the
canonical $\beta = 0$ template (Sec.~\ref{sec:fit-template}) and
held fixed across identities, so the muscle-response term is
shared by all subjects (Sec.~\ref{sec:exp-limitations}).

\subsection{Inverse-Physics Labeling}\label{sec:inverse}

For production labeling, let $p_j(q_\mathrm{jaw})$ be the $15$-D FLAME pose
whose jaw is the projection onto the calibrated physical manifold and whose
global, neck, and eye rotations are zero. The expression-induced skin displacement is
\begin{equation}
\begin{aligned}
\Delta v(\beta, q_\mathrm{jaw}, \psi)
&= \bigl[\mathrm{FLAME}(\beta, p_j(q_\mathrm{jaw}), \psi) \\
&\quad - \mathrm{FLAME}(\beta, p_j(q_\mathrm{jaw}), \psi{=}0)\bigr]
\big|_{V_\mathrm{obs}},
\end{aligned}
\label{eq:deltav}
\end{equation}
restricted to the observed vertices. Subtracting FLAME at the same
projected jaw-only pose with $\psi = 0$ absorbs jaw rotation into $v_{\psi=0}$, so
$\Delta v$ isolates the expression-induced nonrigid displacement
that $R(q_\mathrm{jaw})\,a$ approximates while the rigid jaw component lives
entirely in FLAME's LBS. In our training construction, the global
and neck components and both eye joints are held at zero; the same
$218$ $(\psi,q_\mathrm{jaw})$ states are reused across all $1{,}211$
identities. Jaw pose is retained as an input because jaw
articulation interacts with the expression displacement through
the skinning of the expression offsets. Accordingly, the surrogate
conditions on $(\beta, \psi, q_\mathrm{jaw})$
(Sec.~\ref{sec:gphi}). At inference, the response is formed in the
same jaw-reference frame used for labeling, transported through
the full FLAME LBS pose, and then added to the already posed surface.

The inverse-physics coordinates come from a bounded least-squares
problem over the expression-active channels,
\begin{equation}
a^{\ast}_{\mathcal{I}}(\Delta v,q_\mathrm{jaw})
= \arg\min_{a_{\mathcal{I}} \in [0,1]^{36}}\;
\|R_{\mathcal{I}}(q_\mathrm{jaw})\,a_{\mathcal{I}} - \Delta v\|_2^2
+ \lambda\,\|\mathrm{diag}(s_{\mathcal{I}})\,a_{\mathcal{I}}\|_2^2,
\label{eq:qp}
\end{equation}
a convex quadratic program in which $R_{\mathcal{I}}(q_\mathrm{jaw})$ collects the
$36$ expression-active columns, $s_{\mathcal{I}}$ contains their
column norms, and $\lambda=10^{-4}$; the six Type-C entries are set to zero to form the full
$42$-channel output vector $a^{\ast}$, matching the forward-model
convention of Eq.~\eqref{eq:typec-mask}. The solution is a regularized
projection of $\Delta v$ onto the expression-active columns of
$R(q_\mathrm{jaw})$ under the box constraints. We solve this program
directly with BVLS rather than clipping an unconstrained solution,
and retain the raw solver outputs without bilateral averaging. No full-pose transport occurs
before this solve; $T_{\mathrm{pose}\leftarrow q}$ is applied only to the
solved response in the final forward model.

We construct a parametric training corpus as the Cartesian product
of $1{,}211$ LYHM~\cite{dai2020lyhm} identity coefficients and
$218$ canonical D3DFACS~\cite{cosker2011d3dfacs}
Action-Unit-labeled peak-expression coefficients, yielding the
\emph{MyoFLAME training corpus} of $N = 263{,}998$ parametric
FLAME tuples; running the solve of Eq.~\eqref{eq:qp} on each tuple
produces the corresponding coordinate labels $a^{\ast}$. We refer
to $a^{\ast}$ as \emph{inverse-physics muscle activation
estimates}: regularized projections of FLAME-derived skin
displacement onto the expression-active basis under the box
constraints. They are not in vivo physiological measurements. The
training corpus contains no EMG or other direct measurement of
muscle activity; physiological interpretation would require
calibration against such measurements, as discussed in
Sec.~\ref{sec:exp-limitations}.

\subsection{Neural Surrogate \texorpdfstring{$g_\phi$}{g\_phi}}\label{sec:gphi}

To avoid a bounded-variable least-squares (BVLS) solve at
inference, we train a regressor $g_\phi$ that maps
$(\beta, \psi, q_\mathrm{jaw})$ directly to the $42$-channel
coordinate vector, combining an analytic linear prior with a
learned residual.

Let $D(q_\mathrm{jaw}) \in \mathbb{R}^{11343 \times 100}$
denote the FLAME expression displacement Jacobian at the same jaw
pose, restricted to $V_\mathrm{obs}$. The analytic prior on the expression-active
channels $\mathcal{I}$ (Sec.~\ref{sec:params}) is the ridge
inverse map
\begin{equation}
W_{\mathrm{ph},\mathcal{I}}(q_\mathrm{jaw})
= \bigl(R_{\mathcal{I}}(q_\mathrm{jaw})^\top R_{\mathcal{I}}(q_\mathrm{jaw})
+ \lambda_\mathrm{ph} I\bigr)^{-1}
  R_{\mathcal{I}}(q_\mathrm{jaw})^\top D(q_\mathrm{jaw}),
\label{eq:wph}
\end{equation}
with $\lambda_\mathrm{ph}=10^{-4}$. We compute this plain ridge
map independently at the $25$ jaw-grid cells, without response
rescaling or Laplacian smoothing, and bilinearly interpolate it.
The full $W_\mathrm{ph}(q_\mathrm{jaw}) \in \mathbb{R}^{42 \times 100}$ is
assembled by placing $W_{\mathrm{ph},\mathcal{I}}(q_\mathrm{jaw})$ in the $36$
active rows and zeros in the six Type-C rows. The pre-mask
activation combines this prior with a small learned correction,
\begin{equation}
\tilde{a}_\phi
= \mathrm{clip}_{[0,1]^{42}}\!\Bigl(
W_\mathrm{ph}(q_\mathrm{jaw})\,\psi
+ \boldsymbol{\alpha} \odot
\tanh\bigl(\mathrm{MLP}_\phi(\beta, \psi, q_\mathrm{jaw})\bigr)
\Bigr),
\label{eq:atilde}
\end{equation}
and the full surrogate applies the Type-C mask at the output:
\begin{equation}
g_\phi(\beta, \psi, q_\mathrm{jaw})
= \mathrm{mask}_\mathrm{C}(\tilde{a}_\phi),
\label{eq:gphi}
\end{equation}
with per-muscle learned scale
$\boldsymbol{\alpha} \in \mathbb{R}^{42}$. The MLP residual
models a bounded correction to the analytic prior; the output mask guarantees that Type-C
entries of $g_\phi$ are exactly zero, matching the QP labels and
the forward-model convention. We train $g_\phi$ on the QP labels
with an $\ell_1$ regression objective plus bilateral-symmetry and
sparsity regularizers.

\paragraph{Architecture.} $\mathrm{MLP}_\phi$ has widths
$403\!\to\!256\!\to\!256\!\to\!128\!\to\!42$, with LayerNorm and
GELU after each hidden layer, where
$403 = 300\beta + 100\psi + 3 q_\mathrm{jaw}$; the complete
surrogate has $0.21$\,M trainable parameters. The third jaw feature is the
identically zero protrusion interface slot above. $W_\mathrm{ph}$ is
precomputed offline and stored as the $5\!\times\!5$ grid above.

\paragraph{Temporal behavior.} Because $g_\phi$ is deterministic
and requires no per-frame iterative optimization or stochastic
sampling, MyoFLAME introduces no solver-induced temporal
randomness. Temporal smoothness nevertheless depends on the input
FLAME trajectory and on the local sensitivity of $g_\phi$. When
desired, temporal smoothing can be applied to the input FLAME
trajectory; MyoFLAME itself introduces no separate temporal model.

\paragraph{Trained vs.\ fixed components.} The only
gradient-trained neural component of MyoFLAME is $g_\phi$. The
hybrid basis $R$ is fixed from FEM-based and analytic response
constructions (Sec.~\ref{sec:fit-template}); the
identity-adaptation maps are closed-form least-squares fits
(Sec.~\ref{sec:morphology}); and the layered moduli,
$\sigma_{\max}$, the Type-B ring centers, the Type-C indices, and
the analytic prior $W_\mathrm{ph}$ are fixed by the prescribed
template and configuration or by direct derivation from $R(q_\mathrm{jaw})$ and
$D(q_\mathrm{jaw})$. Refining a small subset (for example,
per-subject moduli from 4D-scan data) is left to future work.

\section{EXPERIMENTS}\label{sec:experiments}

We evaluate surrogate fidelity, consistency with canonical FACS--muscle
associations, FaMoS reconstruction retention, response-basis capacity and
calibration sensitivity, and limitations.

\subsection{Setup}\label{sec:exp-setup}

\paragraph{Splits.} The $263{,}998$-tuple corpus of
Sec.~\ref{sec:inverse} uses identity-disjoint sets of $848$ training, $121$
validation, and $242$ test identities (split seed $0$); only the training set
is used for optimization. Main runs include all $218$ expressions. For
Tab.~\ref{tab:generalization}, a separate seed-$0$ run applies a grouped
expression hold-out: the $218$ expressions form $217$ descriptor groups;
$199$ groups ($200$ expressions) are used for training and $18$ groups
($18$ expressions) are held out, with the duplicate descriptors at indices
$36$ and $217$ remaining together in training. Its four cells cross the identity and expression axes. FaMoS
evaluation uses $95$ subjects and $2{,}638$ peak frames, none of which enter
training. Tab.~\ref{tab:generalization} gives the exact cell sizes.

\paragraph{Metric conventions.} Three displacement references
appear below, and every table names its reference. Surrogate
geometry (Tabs.~\ref{tab:regressor}--\ref{tab:generalization}) is
measured against the QP-forward displacement
$R(q_\mathrm{jaw})\,a^{\ast}$ on the $3{,}781$ observed vertices
$V_\mathrm{obs}$, the deduplicated correspondence set of
Sec.~\ref{sec:forward-formula}; the uncovered remainder has
$5{,}023-3{,}781=1{,}242$ vertices. The overlapping
FLAME masks identify $1{,}050$ vertices in the eyeball masks, $97$ in the lip
and mouth masks, $19$ in the ear masks, and none in the scalp mask. These counts
do not form a partition, and the uncovered support is dominated by the eyes.
Capacity diagnostics (Sec.~\ref{sec:exp-ceiling}) use the fitted
FLAME expression target on $V_R$. FaMoS
(Sec.~\ref{sec:exp-recon}) uses the registered raw peak and the
fitted FLAME surface on all $5{,}023$ vertices. All values are
per-vertex Euclidean RMS.

\paragraph{Training run.} We train $g_\phi$ (Eq.~\eqref{eq:gphi}) for $80$
epochs with AdamW, batch size $2{,}048$, initial learning rate
$3\!\times\!10^{-4}$ with cosine scheduling, weight decay $10^{-4}$, and
gradient-norm clipping at $5$, using eight workers and deterministic
algorithms. The $42$-channel loss combines $\ell_1$, a bilateral term over $20$
pairs (weight $1$), and mean activation (weight $0.01$); the six Type-C
channels and their three pairs remain zero. The residual scale is initialized
at $0.3$. We normalize $\beta$ by standard deviations from the $848$ training
identities and use fixed divisors $0.7$, $40^\circ$, $12^\circ$, and $14$\,mm
for $\psi$, jaw opening, lateral motion, and the zero protrusion interface
slot. The $40^\circ$ value is an input scale; the response grid spans only
$0$--$20^\circ$. Checkpoints for seeds $0$, $1$, and $2$ are selected on the
$121$ validation identities at epochs $14$, $15$, and $16$, respectively; the
expression-split run selects epoch $33$. We report all three independent runs; aggregate mean $\pm$ standard
deviation is reported in text, seed $0$ serves only as a representative
checkpoint, and test metrics are never used for seed selection. Each run uses one NVIDIA L40S.

\paragraph{Runtime.} We evaluate the production seed-$0$ $g_\phi$ on an
NVIDIA L40S at batch size $1$, with the model and input resident on the GPU.
After $50$ warm-up calls, two independent processes each execute five blocks
of $500$ calls. CUDA events with synchronization at each block boundary yield
process means of $0.751$ and $0.806$\,ms. We therefore report approximately
$0.8$\,ms for the activation-coordinate surrogate alone. The measurement
excludes host--device transfer, FLAME LBS, response-basis evaluation, pose
transport, and geometry assembly; we make no end-to-end latency claim from
this measurement.

The constants $\sigma_{\max}=150$\,kPa, $\gamma=0$,
$\lambda=\lambda_\mathrm{ph}=10^{-4}$, symmetry and sparsity weights $1$ and
$0.01$, and FACS threshold $\tau=0.05$ were prescribed in advance; none was
selected using the $242$ test identities or $18$ held-out expressions. The
$\sigma_{\max}$ sensitivity panel uses $\beta=0$ and the ten fixed training
expression indices $0,23,47,69,96,120,143,166,191,217$ solely for sensitivity
analysis, not hyperparameter selection. The teeth-wall correction depends only
on canonical-template geometry and was defined before any data split.

\paragraph{Baselines.} We compare a zero predictor; an expression lookup
(the per-expression mean QP label over $848$ training identities), which is an
oracle dataset-index diagnostic defined only for the $218$ training
expressions; Linear-only, which sets $\alpha=0$ in Eq.~\eqref{eq:gphi} and
retains the closed-form $W_\mathrm{ph}$ prior; and the full MyoFLAME surrogate,
evaluated for three seeds and their prediction ensemble.

\subsection{Surrogate Fidelity}\label{sec:exp-regressor}

\paragraph{Fidelity to the labels.} The QP labels are
identity-invariant to numerical precision (mean standard deviation
$1.18\!\times\!10^{-7}$), and the expression lookup attains
$8.22\!\times\!10^{-8}$ MAE on held-out identities. Consequently,
Tab.~\ref{tab:regressor} measures fidelity and regularization rather than
identity generalization. Three runs yield $0.002803 \pm 0.000177$ MAE, versus
$0.004637$ for the analytic prior; seed $0$ yields $0.002601$. The learned
residual improves coordinate fidelity but not geometry monotonically: the
linear prior has lower QP-forward geometry error than every learned seed
($0.2301$ versus at least $0.3553$\,mm), consistent with the correlated
and nonuniform geometry of the response columns, for which
coordinate-space error need not track displacement-space error.

\begin{table}[t]
\caption{\textbf{Surrogate fidelity to the inverse-physics labels
on $242$ unseen identities ($52{,}756$ samples).} Activation
metrics use the $36$ active channels; geometry is per-vertex
Euclidean RMS against the QP-forward target on $V_R$. nMAE is
normalized by mean $|a^{\ast}|$; sparsity is the $|a_m|<0.05$
fraction. Symmetry over the $17$ active left/right pairs is a
descriptive diagnostic, not an accuracy metric (the zero predictor
is trivially symmetric); the QP labels' own bilateral error is
$0.003018$.}
\label{tab:regressor}
\centering
\small
\setlength{\tabcolsep}{3pt}
\resizebox{\linewidth}{!}{%
\begin{tabular}{@{}lrrrrr@{}}
\toprule
Method & MAE $\downarrow$ & nMAE $\downarrow$ & geom.\ (mm) $\downarrow$ & sparse & sym. \\
\midrule
Zero                                      & $0.013424$ & $1.0000$ & $0.9073$ & $1.0000$ & $0$ \\
Linear-only ($\alpha{=}0$)                & $0.004637$ & $0.3454$ & $0.2301$ & $0.9349$ & $0.002757$ \\
Expression lookup (oracle)                & $8.22{\times}10^{-8}$ & $6.12{\times}10^{-6}$ & $4.76{\times}10^{-6}$ & $0.9164$ & $0.003018$ \\
MyoFLAME ($g_\phi$, seed $0$)             & $0.002601$ & $0.1937$ & $0.3553$ & $0.9184$ & $0.000231$ \\
MyoFLAME ($g_\phi$, seed $1$)             & $0.002881$ & $0.2146$ & $0.6747$ & $0.9176$ & $0.000184$ \\
MyoFLAME ($g_\phi$, seed $2$)             & $0.002927$ & $0.2180$ & $0.4081$ & $0.9181$ & $0.000203$ \\
Three-seed ensemble                       & $0.002747$ & $0.2046$ & $0.4452$ & $0.9188$ & $0.000179$ \\
\bottomrule
\end{tabular}}
\end{table}

\paragraph{Generalization profile.}
Tab.~\ref{tab:generalization} reports the separate seed-$0$ grouped split.
Holding out identities changes MAE only from $0.0025801$ to $0.0025869$;
given label invariance, this confirms the absence of spurious
$\beta$-sensitivity rather than identity generalization. Holding out
expressions raises MAE by about $19\%$ (to $0.0030784$ and $0.0030794$), where
the lookup is undefined and continuous conditioning on
$(\psi,q_\mathrm{jaw})$ is tested. The double hold-out shows no additional
interaction at this precision.

\begin{table}[t]
\caption{\textbf{Identity vs expression axes.} MAE across the four
split cells of the seed-$0$ expression-split run (validation identities
excluded), aggregated independently; the first row is the training cell. MAE uses the
$36$ active channels; geometry is per-vertex Euclidean RMS against
the QP-forward target on $V_R$.}
\label{tab:generalization}
\centering
\small
\setlength{\tabcolsep}{4pt}
\begin{tabular}{@{}lrr@{}}
\toprule
Cell ($\#$samples) & MAE & geom.\ (mm) \\
\midrule
seenID${\times}$seenExpr ($169{,}600$, train)             & $0.0025801$ & $0.35311$ \\
seenID${\times}$unseenExpr ($15{,}264$)                   & $0.0030784$ & $0.39512$ \\
unseenID${\times}$seenExpr ($48{,}400$)                   & $0.0025869$ & $0.35319$ \\
unseenID${\times}$unseenExpr ($4{,}356$, double hold-out) & $0.0030794$ & $0.39530$ \\
\bottomrule
\end{tabular}
\end{table}

\subsection{Consistency with Canonical FACS--Muscle Associations}\label{sec:exp-anatomical}

\paragraph{FACS-reference recovery.} We compile a manually curated
anatomical proxy that maps each Action Unit to its canonical
muscle subset (\emph{e.g.}, AU 12 $\to$ Zygomaticus Major L/R)
following Ekman and Friesen~\cite{ekman1978facs}; it is not
measured muscle ground truth. Of the $218$ D3DFACS expressions,
$175$ have complete mappings, $28$ are partial, and $15$ have no
mapping. The primary set contains the $144$ complete mappings
($66.1\%$ of the $218$) whose reference sets use only Type-A/B
channels; the $31$ complete mappings requiring masked Type-C
channels are scope exclusions due to structural masking. Learned
rows use $g_\phi$ outputs averaged over the $242$ held-out
identities (justified by the measured identity invariance), while
the QP row uses their held-out QP targets; the expression lookup
has the same displayed values. We report threshold metrics at
$\tau = 0.05$ and ranking over the $36$ active channels
(Tab.~\ref{tab:au-hits}).
The supplement tabulates the complete mapping for all 218
expressions: each row gives the parsed AUs, reference muscles,
coverage status (complete, partial, or unmapped), Type-C
involvement, source and rationale, and any exclusion reason. Separate records contain the $203$ nonempty
mappings, list the $15$ unmapped expressions with one-line reasons, and
identify the $31$ complete mappings excluded because they require structurally
masked Type-C muscles.

\begin{table}[t]
\caption{\textbf{Agreement with the FACS anatomical proxy on $144$
fully mapped Type-A/B expressions.} Recall, unconditional
precision (empty predictions count as zero), and F1 use
$\tau = 0.05$; each is computed per expression and macro-averaged.
Hit@$k$ and the mean first-reference-muscle rank are tie-aware
over the $36$ active channels, with uniform ordering within ties.}
\label{tab:au-hits}
\centering
\small
\setlength{\tabcolsep}{3pt}
\resizebox{\linewidth}{!}{%
\begin{tabular}{@{}lrrrrrr@{}}
\toprule
Method & R@.05 & P@.05 & F1@.05 & Hit@1 & Hit@3 & first rank $\downarrow$ \\
\midrule
Linear-only          & $14.85\%$ & $25.16\%$ & $16.95\%$ & $32.64\%$ & $48.61\%$ & $4.82$ \\
QP labels            & $18.92\%$ & $29.45\%$ & $21.22\%$ & $28.47\%$ & $45.83\%$ & $4.87$ \\
$g_\phi$ seed $0$    & $17.73\%$ & $28.58\%$ & $20.02\%$ & $29.86\%$ & $45.83\%$ & $5.15$ \\
$g_\phi$ seed $1$    & $18.17\%$ & $29.12\%$ & $20.54\%$ & $29.86\%$ & $46.53\%$ & $5.51$ \\
$g_\phi$ seed $2$    & $18.17\%$ & $29.09\%$ & $20.50\%$ & $29.17\%$ & $46.61\%$ & $5.11$ \\
Three-seed ensemble  & $17.73\%$ & $28.81\%$ & $20.09\%$ & $29.86\%$ & $45.83\%$ & $5.23$ \\
\bottomrule
\end{tabular}}
\end{table}

\begin{figure*}[t]
\centering
\includegraphics[width=0.99\linewidth]{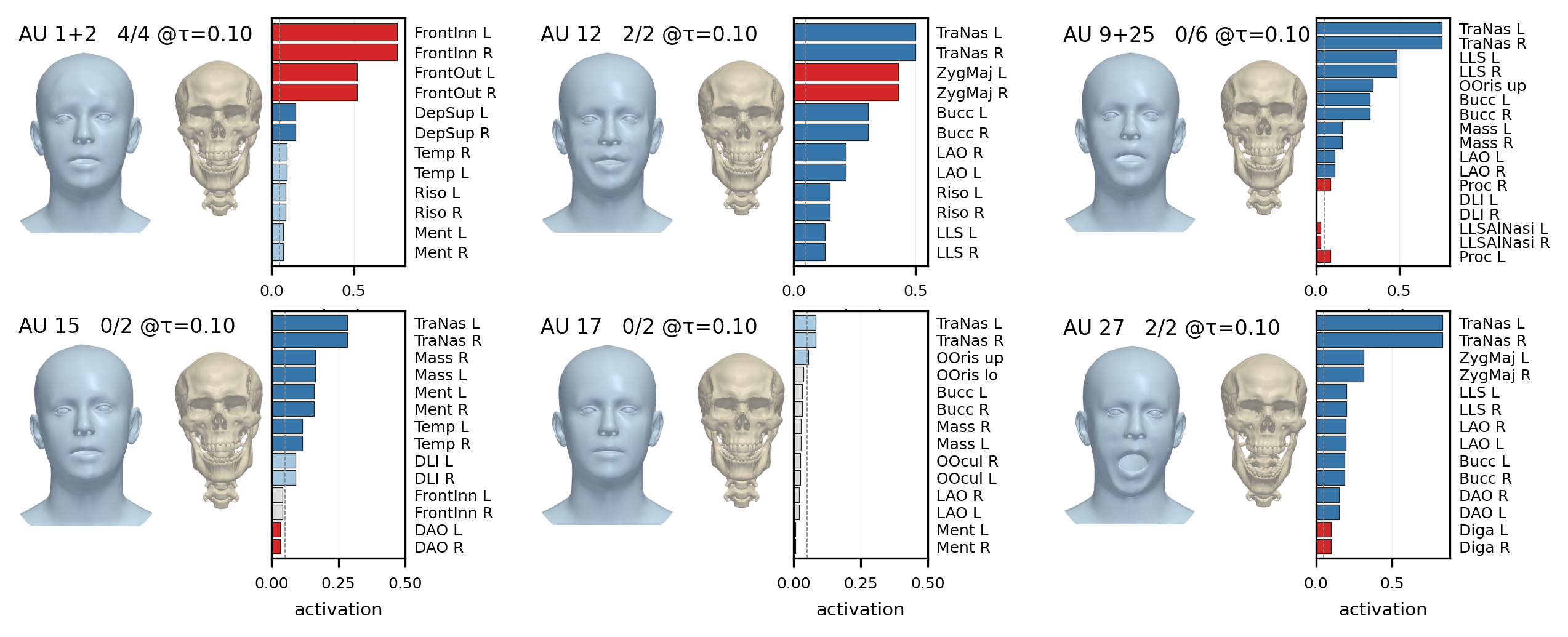}
\caption{\textbf{Consistency with canonical FACS--muscle
associations on six representative
D3DFACS~\cite{cosker2011d3dfacs} Action Units.} For each AU we
render the MyoFLAME forward mesh (left) and a horizontal bar plot
of the top-ranked coordinate channels plus any FACS-reference
muscles outside the top-ranked set (right). Reference muscles per
Ekman and Friesen~\cite{ekman1978facs} are highlighted in red;
predicted strong, mild, and quiescent coordinates in dark blue,
light blue, and grey; Type-C channels are structurally zero and
appear grey. AU 1+2 activates the Frontalis channels and AU 12
activates Zygomaticus Major above $\tau$; failure cases are also
included.}
\Description{Grid of six Action Unit panels arranged three by two;
each panel pairs a rendered MyoFLAME face with a horizontal bar
chart of the top-ranked muscle activation coordinates,
highlighting the FACS-reference muscles in red against predicted
coordinates in blue, with structurally zero jaw channels in grey.}
\label{fig:au-vis}
\end{figure*}

\paragraph{Qualitative examples.} Fig.~\ref{fig:au-vis} renders
six representative AUs with their predicted coordinate patterns
and the FACS-reference muscles highlighted; the panels include
both recovered cases (AU 1+2, AU 12) and failure cases.

\paragraph{Ranking behavior.} The linear-only prior has the
highest Hit@1 and Hit@3, whereas the QP-label row has the highest
threshold F1. The learned rows improve F1 over the linear prior, but neither
match the QP-label F1 nor improve Hit@$k$. We therefore interpret the table as
limited agreement with a manual proxy, not physiological validation.

\paragraph{Sparsity, symmetry, and dynamic range.} Across the raw
QP labels, $91.64\%$ of entries over the $36$ active channels are
below $0.05$. The active count has median $3$, mean $3.01$, and
maximum $7$ per sample. The mean bilateral error over the $17$
active left/right pairs is $0.003018$, and no label reaches the
upper bound. These statistics are computed on the raw solver
outputs; neither bilateral label averaging nor a tonic offset is applied.

\subsection{Reconstruction Retention on FaMoS}\label{sec:exp-recon}

\paragraph{FaMoS evaluation.} We forward-evaluate MyoFLAME on
$2{,}638$ FaMoS~\cite{bolkart2023instant} peak frames spanning
$95$ subjects. The input registrations already provide fixed
$5{,}023$-vertex FLAME-topology correspondence. For each sequence, the
lexicographically first frame defines rest, and the frame with the largest
maximum per-vertex displacement from rest defines the peak. We fit all $300$
identity coefficients $\beta$ to the rest frame by linear least squares over
all vertices. With identity fixed, SciPy trust-region reflective least squares
(at most $200$ evaluations) fits the peak-frame neck and jaw axis--angle
parameters, translation, and $100$ expression coefficients; global and eye rotations remain zero, and no additional
rigid alignment is applied.

We project the fitted jaw onto the calibrated
$[0,20]^\circ\times[-12,12]^\circ$ jaw-grid domain
(Sec.~\ref{sec:params}). A case lies on its boundary when
the projected opening or lateral coordinate is within $10^{-7}$\,rad
($\approx5.7\!\times\!10^{-6}$ deg) of a grid edge; $720$ of $2{,}638$ frames
meet this criterion, indicating limited jaw coverage rather than numerical
clamping. The two panels of Tab.~\ref{tab:famos} use, respectively, the
registered raw peak and fitted FLAME expression target on all $5{,}023$
vertices. Because $\beta$, $\psi$, pose, and translation are fit from these
scans, the experiment measures reconstruction retention rather than independent
scan-to-parameter inference.

\begin{table}[t]
\caption{\textbf{FaMoS~\cite{bolkart2023instant} evaluation
($2{,}638$ samples, $95$ subjects).} Every value is per-frame
per-vertex Euclidean RMS on all $5{,}023$ vertices. The first
panel uses the registered raw peak as target; the second uses the
fitted FLAME~\cite{li2017flame} expression surface, against which
the FLAME fit itself is identically zero. ``Subj.'' is the mean of
subject-level means.}
\label{tab:famos}
\centering
\small
\setlength{\tabcolsep}{4pt}
\resizebox{\linewidth}{!}{%
\begin{tabular}{@{}lrrrr@{}}
\toprule
Method & median & mean & p95 & subj.\ mean \\
\midrule
\multicolumn{5}{@{}l}{Target: registered raw peak} \\
FLAME fit                         & $2.8101$ & $3.3307$ & $6.3317$ & $3.3330$ \\
Zero expression                   & $4.4455$ & $4.8883$ & $8.3787$ & $4.8904$ \\
Linear-only                       & $4.1523$ & $4.6718$ & $8.2491$ & $4.6742$ \\
MyoFLAME $g_\phi$ (seed $0$)      & $4.1888$ & $4.6872$ & $8.2326$ & $4.6895$ \\
Three-seed ensemble               & $4.2167$ & $4.7039$ & $8.2157$ & $4.7062$ \\
Bounded basis fit (BVLS, no ridge) & $4.0612$ & $4.5735$ & $8.1146$ & $4.5759$ \\
\midrule
\multicolumn{5}{@{}l}{Target: fitted FLAME expression surface} \\
Zero expression                   & $3.3127$ & $3.4672$ & $5.7442$ & $3.4681$ \\
Unconstrained span ($36$ cols.)   & $2.6546$ & $2.8340$ & $4.6575$ & $2.8349$ \\
Bounded QP labels ($36$ cols.)    & $2.8989$ & $3.1159$ & $5.2591$ & $3.1170$ \\
Linear-only                       & $2.9920$ & $3.2188$ & $5.4311$ & $3.2199$ \\
MyoFLAME $g_\phi$ (seed $0$)      & $3.0166$ & $3.2280$ & $5.3942$ & $3.2289$ \\
Three-seed ensemble               & $3.0535$ & $3.2433$ & $5.4159$ & $3.2442$ \\
\bottomrule
\end{tabular}}
\end{table}

Against raw peaks, for each reported MyoFLAME and basis row, all $95$
subject-level paired differences favor the FLAME fit; two-sided Wilcoxon
signed-rank tests give $p = 2.60\!\times\!10^{-17}$ for each comparison.
Even the per-frame bounded basis fit is $1.2428$\,mm worse in
subject-macro mean. The sample-level raw-scan mean across
learned seeds is $4.7192\pm0.0427$, and seed $0$ was not selected from these
test errors. The fitted-target rows are computed directly against their shared
target, support, metric, and aggregation rather than by subtracting raw-scan
errors. The
unconstrained span is refit in the final pose; the bounded production jaw-only
QP target is transported to the recorded pose before scoring.

\paragraph{Companion consistency.} For any $\beta$ and pose, setting
$\psi=\mathbf{0}$ makes $W_\mathrm{ph}\psi=0$, and the neutral-expression
condition enforces $a=0$, leaving $v_{\psi=0}$ unchanged. FaMoS confirms zero per-vertex
deviation to float32 precision. This verifies the by-construction gate of
Sec.~\ref{sec:forward-formula}; it is not a learned result and does not remove
the raw-scan FLAME fitting error.

\paragraph{Identity adaptation.} The optional $\beta$-linear anatomy maps of
Sec.~\ref{sec:morphology} are absent from the response basis and from
Tabs.~\ref{tab:regressor}--\ref{tab:famos}; they provide no evidence for
surrogate generalization.

\subsection{Basis Capacity and Calibration Sensitivity}\label{sec:exp-ceiling}

To isolate response-basis capacity from surrogate error, for each of the $218$
canonical expressions we rank the $36$ active columns by the full-QP solution
and refit each nested top-$m$ subset by unregularized BVLS,
\begin{equation}
a^{\ast}_{S_m} = \arg\min_{a \in [0,1]^{m}}
\bigl\|R_{S_m}(q_\mathrm{jaw})\,a - \Delta v\bigr\|_2^2.
\label{eq:topm}
\end{equation}
Each fit uses only active columns; it neither clips an unconstrained ridge
solution nor includes Type-C columns. Pooled explained displacement energy,
$1 - \sum\|r\|^2 / \sum\|\Delta v\|^2$ without centering, rises
from $1.54\%$ at $m=1$ to $48.54\%$ at $m=20$ and saturates at
$48.60\%$ by $m=30$ (Tab.~\ref{tab:ceiling}). Because rankings are
expression-specific, saturation at $m=20$ does not imply a universal
$20$-muscle subset.

\begin{table}[t]
\caption{\textbf{Nested bounded basis capacity on $218$
expressions.} Pooled explained displacement energy and pooled
per-vertex Euclidean RMS on $V_R$; every subset is refit by
unregularized BVLS with per-expression oracle-ranked nested
subsets.}
\label{tab:ceiling}
\centering
\small
\setlength{\tabcolsep}{7pt}
\begin{tabular}{@{}rrr@{}}
\toprule
Top-$m$ & energy $\uparrow$ & RMS (mm) $\downarrow$ \\
\midrule
$1$  & $0.0154$ & $1.6372$ \\
$2$  & $0.0401$ & $1.6165$ \\
$3$  & $0.0543$ & $1.6045$ \\
$5$  & $0.1791$ & $1.4949$ \\
$10$ & $0.4406$ & $1.2341$ \\
$20$ & $0.4854$ & $1.1836$ \\
$30$ & $0.4860$ & $1.1830$ \\
$36$ & $0.4860$ & $1.1830$ \\
\bottomrule
\end{tabular}
\end{table}

At each jaw state, the linearized response columns remain fixed during
the solve and do not update element orientation, so finite-rotation and
large-strain effects such as lip curl over the teeth can remain outside
their span. Corotational or nonlinear response construction is
a natural extension (Sec.~\ref{sec:exp-limitations}).

\paragraph{AU-displacement capacity control.} On the same projected jaw-only
fitted-FLAME targets, we fit a $34$-column binary-AU displacement basis in a
grouped five-fold expression split (Sec.~\ref{sec:exp-setup}), using ridge
$10^{-3}$. Held-out AU intensities are solved non-negatively with ridge
$10^{-4}$ and no upper bound, a looser constraint than the production
$[0,1]^{36}$ muscle QP. Mean per-expression RMS on $V_R$ is $0.3428$\,mm for
the AU basis and $1.1010$\,mm for the muscle basis, with the AU basis lower on
all $218$ expressions. This AU control has greater held-out displacement-reconstruction
capacity under its data-fitted basis and looser coefficient constraint;
the muscle representation instead provides named bilateral anatomical
coordinates and an explicit physics-derived forward model.

\paragraph{Sensitivity to $\sigma_{\max}$.} We rerun the production $36$-D
projected-jaw QP at $100$, $150$, $200$, and $300$\,kPa on the fixed
ten-expression training panel; Tab.~\ref{tab:sigmamax} reports means over the
panel. Type-A FEM columns scale with $\sigma_{\max}$, whereas analytic Type-B
columns do not. Across these settings, rankings and top-$5$ sets remain nearly
stable, compensating coordinates preserve the mean geometry RMS of
$1.0646$\,mm, and absolute coordinate magnitude remains calibration-dependent.
This behavior is consistent with compensatory rescaling of the Type-A
coordinates as their FEM response columns change magnitude, while the
unscaled Type-B channels and the bounded solve prevent exact scale
invariance in general.

\begin{table}[t]
\caption{\textbf{Sensitivity to the maximum active stress
$\sigma_{\max}$.} Top-$5$ set IoU and rank correlation are
measured against the production $150$\,kPa setting; amplitude is
the overall mean activation ratio.}
\label{tab:sigmamax}
\centering
\small
\begin{tabular}{@{}lccc@{}}
\toprule
$\sigma_{\max}$ (kPa) & Top-$5$ IoU & Rank corr. & Amp.\ ratio \\
\midrule
100        & $0.9667$ & $0.99963$ & $1.397$ \\
150 (ours) & $1.0000$ & $1.00000$ & $1.000$ \\
200        & $0.9667$ & $0.99954$ & $0.802$ \\
300        & $0.9667$ & $0.99832$ & $0.603$ \\
\bottomrule
\end{tabular}
\end{table}

\subsection{Limitations and Future Work}\label{sec:exp-limitations}

These inverse-physics coordinates are not in vivo measurements; physiological
or clinical interpretation requires direct calibration, for example against
surface EMG. The identity-adaptation maps are fitted on $1{,}211$
LYHM~\cite{dai2020lyhm} identities, and their reported fidelity is in-sample
rather than cross-population validation. The response basis is shared across
identities. Moreover, the identity-invariant labels at a fixed pose mean that
unseen-identity cells do not demonstrate a learned $\beta$-conditioned
activation relation, and the Cartesian-product tuples are parametric
constructions rather than observed performances of the paired LYHM
identities.

The $36$-column basis explains $48.60\%$ of pooled target energy over $3{,}781$
of $5{,}023$ vertices (Sec.~\ref{sec:exp-ceiling}); these are separate limits
on in-support capacity and surface coverage. On FaMoS, bounded per-frame
fitting remains less accurate than FLAME for every subject, and $720$ cases
reach the jaw-grid boundary. Correlated columns admit nearly equivalent
regularized solutions, limiting channel identifiability. MyoFLAME has no
temporal model; any smoothness derives from the input FLAME trajectory
(Sec.~\ref{sec:gphi}). The FACS analysis evaluates canonical action--muscle
association consistency rather than physiological accuracy. Absolute scale
depends on $\sigma_{\max}$, and neither material nor activation scales have
subject-specific validation. Future work should expand surface support, jaw range, and the
muscle vocabulary, introduce nonlinear response construction, and
calibrate layered moduli, $\sigma_{\max}$, and TMJ kinematics
from 4D scans or EMG. Another promising direction is to incorporate
muscle-level coordinates into controllable facial synthesis,
complementing existing approaches that primarily condition
generation on appearance and identity attributes
\cite{liu2022controllable,kim2023dcface}.

\section{CONCLUSION}\label{sec:conclusion}
We presented MyoFLAME, a drop-in biomechanical companion to
FLAME that returns $42$ named muscle activation coordinates
together with FLAME-aligned skull and skin meshes for FLAME
parameter triplets. The coordinates are defined by a constrained,
regularized inverse-physics projection of FLAME's expression
displacement onto the columns of a jaw-conditioned hybrid
muscle-response model, combining linear-elastic FEM columns for
the bone-to-skin and jaw muscles with analytic ring-contraction
columns for the sphincters. Closed-form $\beta$-linear
displacement maps supply per-subject skull and muscle-attachment
geometry, while the response basis remains canonical across
identities, and a lightweight deterministic regressor amortizes
the inverse solve at inference. By construction, the companion
agrees exactly with FLAME whenever FLAME predicts no expression,
so it attaches to existing FLAME pipelines without disturbing
them. The coordinates are not in vivo physiological
measurements; their value is structural: a named, bilateral,
per-muscle vocabulary with an explicit physics-derived forward
model.

\begin{acks}
This work was supported in part by the National Science Foundation under Grant FMitF-2319242 and by the NVIDIA Academic Grant Program through an award to Feng Liu.
\end{acks}

\bibliographystyle{ACM-Reference-Format}
\bibliography{references}

\end{document}